\documentclass[fleqn,usenatbib]{mnras}

\usepackage{amssymb, aas_macros}
\usepackage{newtxtext,newtxmath}
\usepackage[T1]{fontenc}
\usepackage{graphicx}
\usepackage{amsmath}
\usepackage{placeins}
\usepackage{dcolumn}
\usepackage{xcolor}

\newcolumntype{d}{D{.}{.}{-1}}

\newcommand{\be}{\begin{equation}}
\newcommand{\ee}{\end{equation}}
\newcommand{\UV}{\rm UV}
\newcommand{\sig}{\sigma_{\UV}}
\newcommand{\MUV}{M_{\UV}}
\newcommand{\Mh}{M_{\rm h}}
\newcommand{\Msun}{M_{\odot}}
\newcommand{\eps}{\epsilon_{\star}}
\newcommand{\epsUV}{\epsilon_{\star, \UV}}
\newcommand{\lt}{\log_{10}}
\newcommand{\PMUV}{\mathcal{P}(\MUV|\Mh)}

\title[Chaos at cosmic dawn]{Chaos at cosmic dawn: Constraining mass- and redshift-dependent stochasticity with high-redshift UV luminosity functions}

\author[E. Bregou et. al.]{
Emily Bregou,$^{1, 2}$\thanks{E-mail:ebregou@utexas.edu} 
Michael Boylan-Kolchin,$^{1,2,3}$ and  
Julian B. Mu\~noz$^{1,2,3}$
\\
$^{1}$Department of Astronomy, The University of Texas at Austin, 2515 Speedway, Stop C1400, Austin, TX 78712, USA\\
$^{2}$Cosmic Frontier Center, The University of Texas at Austin, Austin, TX 78712, USA\\
$^{3}$Weinberg Institute for Theoretical Physics, The University of Texas at Austin, Austin, TX 78712, USA}

\date{Accepted XXX. Received YYY; in original form ZZZ}

\pubyear{\the\year{}}

\begin{document}
\label{firstpage}
\pagerange{\pageref{firstpage}--\pageref{lastpage}}
\maketitle

\begin{abstract}
The James Webb Space Telescope (JWST) has found an overabundance of bright galaxies at redshifts $z>10$ compared to pre-launch predictions. One plausible solution is increased stochasticity in early galaxy formation: common, low-mass galaxies can temporarily be much brighter than their time-averaged luminosity through episodes of high star formation. We develop an analytic model to investigate the mass and redshift dependencies of stochasticity, parameterized as $\sigma_{\rm{UV}}$, required to explain the galaxy UV luminosity function (UVLF) for $z=4-12.5$. We find that increasing stochasticity at $z\gtrsim8$ explains the data without evolving star formation efficiency or modifying dust properties. Additionally, the UVLF data show no preference for mass-dependent stochasticity. When extending our models to earlier times, we find that $\sigma_{\rm{UV}}$ must be smaller than 1.6 mag so as not to overpredict the UVLF at $z \sim 16$, indicating a possible ceiling on variability. We also demonstrate how measurements of the bright end of the UVLF at $6 \lesssim z \lesssim 9$, within the reach of \textit{Roman}, can break degeneracies related to star formation in the most massive halos.

\end{abstract}




\section{Introduction}

JWST has allowed us to probe galaxies in the $z\gtrsim10$ universe for the first time, reaching the earliest stages of galaxy formation. Peering back to cosmic dawn has uncovered a multitude of surprises that promise to revolutionize our understanding of the origins and evolution of galaxies. One of the key discoveries of JWST is that the abundance of UV-bright galaxies declines very little past $z\simeq10$ \citep{Harikane23, Finkelstein24, Donnan24, Whitler25}, inconsistent with the majority of pre-JWST predictions. This unexpected discovery poses a challenge to our understanding of how galaxies form and evolve, indicating that previous models are incomplete.

At $z\lesssim 10$, simple models can capture the relevant physics to predict the UVLF, which measures the abundance of UV-bright star-forming galaxies. In these models, star formation is fueled by the accretion of gas onto the host halo, which is then converted to stars with a halo mass-dependent efficiency that captures the suppression of star formation from feedback. This yields a tight relation between UV brightness and halo mass \citep{Mason15, SF16, Tacchella18}. Past works found that the evolution of the UVLF can be fully explained by the evolving halo mass function (HMF) without need for evolution in the galaxy-halo connection \citep{Mason15, Tacchella18}.

The failure of these pre-JWST models to reproduce the abundance of UV-bright galaxies at $z \gtrsim 10$ indicates that one or more of their key assumptions must be flawed. A variety of solutions have been proposed to bring models in line with observations. One type of solution is to increase the typical UV brightness of early galaxies. This could be due to increased star formation efficiency ($f_\star$;~\citealt{Dekel23, Somerville25, Mauerhofer25, Kar26}) or a top-heavy initial mass function (IMF; \citealt{Trinca24, Hutter25, Mauerhofer25}).  A lack of dust obscuration could similarly boost brightness in the most massive objects \citep{Ferrara23}. The other type of explanation invokes increased stochasticity, a general term used to describe a loosening of the relationship between a dark matter halo and the properties of its galaxy, in this case UV luminosity. Given the steep decline in abundance towards more massive halos, if even a small fraction of the more common low-mass halos hosted bright galaxies, it would significantly boost their number density \citep{Shen23, MF23}. 

In this work, we investigate stochasticity as a driver of the high-redshift UVLF. Specifically, we ask how stochasticity must evolve with halo mass and redshift to explain observations and what that evolution implies about its physical origin. Bursty star formation observed in the early universe is likely to cause stochasticity because it introduces UV variability through ``on” and ``off” phases of star formation. Reconstructions of individual galaxies’ star-formation histories (SFHs) at high redshift show evidence of burstiness, with dramatic upticks \citep{Tacchella23, Topping24, Helton25, RR26, Naidu26} or downturns \citep{Endsley23, Endsley24, Harikane26, Khullar26} in star formation rate (SFR). Though it is difficult to constrain burstiness in galaxies as a population, there is evidence that SFHs are burstier on average at high redshift \citep{Ciesla24, Dressler24, Cole25, Looser25, Mitsuhashi26, Holst26, Tang26}. Nevertheless, the level of burstiness-driven stochasticity and the relative contribution of different physical mechanisms driving burstiness remain unclear. Does burstiness occur when feedback overcomes the shallow gravitational wells of small halos as seen in simulations that resolve the interstellar medium \citep[e.g.][]{Muratov15}? Does feedback act too slowly in the dense environments of the early universe \citep{FG18, FM22}? Are we observing a failure mode of feedback in high-mass halos at early times \citep{Boylan-Kolchin25}? Or perhaps the stochastic effects of small numbers of star-forming clusters \citep{FG18}? Understanding the mass and redshift dependencies of stochasticity will allow us to unravel this puzzle while probing the poorly understood feedback processes in the earliest galaxies.

To this end, we model the UVLF via flexible treatments of star formation, dust, and mass- and redshift-dependent stochasticity. While mass-dependent \citep{Gelli24} and redshift-dependent \citep{Munoz23, Shen23} stochasticity have been employed individually to fit the UVLF data, our framework allows us to place joint constraints on both dependencies, allowing us to disentangle the differing feedback processes that may contribute. Fitting free parameters to $z=4-12.5$ UVLF data, our key result is that increasing stochasticity at $z\gtrsim8$ can explain the data without evolving star formation efficiency or modified dust properties. In this model, the UVLF data have no clear preference for mass-dependent stochasticity. 

This paper is organized as follows: In Section \ref{sec: modeling}, we introduce the model that describes the mapping between halo mass and UV brightness given star formation efficiency, stochasticity, and dust; we also describe our procedure for fitting the free parameters in our models and the datasets used. In Section \ref{sec: results}, we present our results, discussing how well three models of varying complexity fit the data. In Section \ref{sec: discussion}, we provide constraints on the mass and redshift dependencies of stochasticity and interpret our results in the context of the physical drivers of stochasticity. We also discuss the evolution of star formation efficiency in our models and make predictions for what can be constrained at higher redshift and with the \textit{Nancy Grace Roman Space Telescope}. In Section \ref{sec: conclusions}, we provide our conclusions. Throughout this work we assume a flat $\Lambda$CDM cosmology with $h=0.7$, $\Omega_\mathrm{m}=0.3$, $\sigma_8 = 0.85$, $n_\mathrm{s} = 0.966$, and $\omega_\mathrm{b} = 0.022$, and use AB magnitudes \citep{OG83}.

\section{Modeling the UVLF} \label{sec: modeling}
Here we describe the base model and the extensions that allow us to determine both the redshift and mass dependence of stochasticity. To construct the UVLF, we assume that each halo above the atomic cooling limit hosts exactly one galaxy and that the UV magnitude, $\MUV$, of the galaxy follows a probabilistic distribution that is a function of halo mass, $\PMUV$ \citep[see also][]{Trenti10, Tacchella13, Mason15, Munoz23}. 

The UVLF is defined as an integral over the halo mass function, $\mathrm{d}n/\mathrm{d}\Mh$, multiplied by $\PMUV$:
\be
\phi_{\UV} \equiv \frac{\mathrm{d}n}{\mathrm{d} \MUV} = \int \mathrm{d} \Mh \frac{\mathrm{d}n}{\mathrm{d}\Mh} \PMUV,
\ee
For this work, we use the high-redshift halo mass function described by \citet{Yung24}.

To measure the UVLF observationally, galaxies are binned by their redshifts and brightnesses. We calculate the modeled UVLF using the same bins as the observational data:
\be
\phi_{\UV}^{\rm bin} = \int \mathrm{d}z\, W_z(z) \int \mathrm{d}\MUV W_{\UV}(\MUV) \phi_{\UV}(\MUV,z)\ ,
\ee
where $W_z(z)$ is a normal distribution centered on the central redshift of a given redshift bin with $\sigma = \Delta z$, the width of the bin. $W_{\UV}$ is a tophat that matches the $\MUV$ binning in a given dataset.

The modeling of the galaxy-halo connection is contained in $\PMUV$, which is described as a normal distribution:
\be
\PMUV = \frac{1}{\sqrt{2\pi}\sig} \exp\left(-\frac{(\MUV - \overline M_{\UV})^2}{2\sig^2}\right). 
\label{eq: PMUV}
\ee
Both the mean brightness, $\overline M_{\UV}$, and the width of the distribution, $\sig$, depend on halo mass and redshift and arise from parametrizing the different physical processes at play (as we describe in the following subsections). The normal distribution for $\PMUV$ emerges from a lognormal distribution of star formation rates, which is found across simulations such as SERRA \citep{PF23} and BonFIRE/CampFIRE \citep{Samuel26}, though other physics may produce different distributions. 

\subsection{Modeling the average galaxy-halo connection}\label{sec: MUVbar}
The mean UV brightness $\overline M_{\rm UV}$ as a function of halo mass is set by the following physical processes: 
\begin{itemize}
    \item Gas is accreted onto the halo. $\dot M_{\rm{gas}} = f_b \dot \Mh$ where $f_\mathrm{b}\approx 0.16$ is the baryon fraction \citep{Planck20} and the halo accretion rate $\dot \Mh$ is described in Section \ref{sec: halo accretion}.
    \item Gas is converted into stars with efficiency $f_\star$, as described in Section \ref{sec: sfe}. 
    \item Stellar populations produce UV light with a conversion factor described in Section \ref{sec: SFR to UV}
    \item UV light is attenuated by dust as described in Section \ref{sec: dust}.
\end{itemize}
We will now explore how these processes are modeled in more detail. 

\subsubsection{Halo accretion rate} \label{sec: halo accretion}
To model the halo accretion rate, we adopt a fit to cosmological simulations from \citet{RP16}:
\be
\dot \Mh(\Mh, z)= \beta(z) (\Mh / 10^{12}\Msun)^{\alpha(z)}E(z)\,
\ee
where $E(z)$ is the normalized expansion rate $H/H_0$:
\be
E(z) = \sqrt{\Omega_{\Lambda,0}+\Omega_{\rm{m}, 0}(1+z)^3}\ ,
\ee
for $z \ll 10^{3}$,
\be 
\log \beta(z) = \beta_0 + \beta_1\left(\frac{1}{1+z}\right) + \beta_2\left(\frac{1}{1+z}\right)^2\ ,
\ee
and
\be
\alpha(z) = \alpha_0 + \alpha_1\left(\frac{1}{1+z}\right) + \alpha_2 \left(\frac{1}{1+z}\right)^2\ .
\ee
We use the parameter values that correspond to the dynamically averaged accretion rate: $(\beta_0, \beta_1, \beta_2) = (2.730, -1.828, 0.654)$; $(\alpha_0, \alpha_1, \alpha_2) = (1.0, 0.329, -0.206)$. This fitting function captures key features expected in halo accretion, including faster accretion onto larger halos and at early times across halo masses \citep{FMBK10}.

We have tested different halo accretion models and find that they do not affect our main conclusions, as discussed in Appendix \ref{sec: effect of Mhdot}.

\subsubsection{Star formation efficiency} \label{sec: sfe}
Motivated by past work (e.g. \citealt{Moster10}), we model star formation efficiency ($f_\star$) as a double power law over halo mass:
\be
f_\star = \frac{2 \,\eps}{ (\Mh/M_{\rm{c}})^{-\alpha} + (\Mh/M_{\rm{c}})^{\beta}}\ .
\ee 
The star formation efficiency peaks at $\Mh = M_{\rm{c}}$ with an efficiency of $\eps$. The two power law indices, $\alpha$ and $\beta$, represent the reduced efficiency in low and high-mass halos. Low-mass halos are commonly assumed to be regulated by stellar feedback whereas high-mass halos are regulated by AGN feedback and virial shocks (e.g. \citealt{SD15}). This simple form for $f_\star(\Mh)$ includes only four free parameters that must be fit to data. Nevertheless, this form is flexible enough to describe the UVLF over billions of years of cosmic time \citep{Tacchella18} as well as reproduce the results of full hydrodynamic cosmological simulations such as IllustrisTNG \citep{SMB22} and THESAN-ZOOM \citep{Shen26}. We note, however, recent results indicating a possible flattening in the low-mass slope of star formation efficiency \citep{Sun26} which we do not explore in this work.

For each parameter governing the star formation efficiency ($\alpha$, $\beta$, $M_{\rm{c}}$, $\epsilon_\star$), we explore changes in feedback mechanisms and feedback efficiency in different halo masses over time. We adopt the following form for the redshift evolution of a given parameter, $\theta$:
\be
\theta(z) = \theta_0 + (z-8)\,d\theta/dz\ ,
\label{eq: param evolution}
\ee
where $\theta_0$ represents the value of the parameter at $z=8$; $\theta_0$ and $d\theta/dz$ can both be fit as free parameters. We vary $\alpha$, $\beta$, $\lt(\eps)$, and $\lt(M_{\rm{c}}/\Msun)$ linearly with redshift.

\subsubsection{Star formation to UV light conversion} \label{sec: SFR to UV}

Given the rate of gas accretion onto the halo and the efficiency of converting that gas to stars, we can calculate the SFR: 
\be
\dot M_\star = f_{\star} f_{b} \dot M_{\rm{h}} \,, 
\ee
which is related to mean UV luminosity as:
\be
\bar{L}_{\UV}(\Mh) = \dot M_\star/\kappa_{\UV},
\ee
where $\kappa_{\UV}$ is a conversion factor that encodes recent star formation history, metal enrichment, and choice of IMF.

The star formation efficiency, $\eps$, is a single free parameter that incorporates other parameters that are fully degenerate and not fit individually, as discussed in \cite{Munoz23}. The parameters $\kappa_{\rm UV}$ and $\dot M_{\rm{h}}$ are each degenerate with $\eps$ in the UVLF. We define $\epsUV$ to encode variations in either $\eps$ or $\kappa_{\UV}$:
\be
\epsUV \equiv \eps \left(\kappa_{\UV}/\overline{\kappa_{\UV} }\right)^{-1}\ ,
\ee
where $\overline{\kappa_{\UV}} = 1.15 \times 10^{-28}$ ($\Msun\,\rm yr^{-1}$)/(erg s$^{-1}$) as in \cite{Madau14}.

\subsubsection{Dust attenuation} \label{sec: dust}
Stellar evolution and supernovae create dust that absorbs UV light and re-emits it at longer wavelengths. This effect is more pronounced at lower redshifts and in brighter galaxies (which have experienced more star formation).

To account for dust, we add a (strictly positive) attenuation factor $A_{\UV}$ to the intrinsic magnitude $\MUV$:
\be
\label{eq: dust}
A_{\UV}= C_0 + C_1\, \bar \beta(\MUV) + 0.2 \ln (10)\, C_1^2 \,\sigma_\beta^2,
\ee
where $(C_0, C_1) = (4.43, 1.99)$ as in \citet{Meurer99} by default. Here, $\bar \beta(\MUV)$ represents the mean UV slope as a function of $\MUV$, for which we use the relationship from \citet{Bouwens14} calibrated for $z=4-8$. Following \citet{Mason22}, we apply the $\bar \beta(\MUV; z=8)$ relationship for all $z>8$. We use a fixed $\sigma_\beta = 0.34$ as in \citet{Tacchella18}, which can be absorbed into the definition of $C_0$. 

It has been suggested that lack of dust attenuation, caused by feedback-driven outflows pushing dust to higher radii and reducing its optical depth, could explain the UV-bright galaxies at high redshift \citep[e.g.][]{Ferrara23}. We explore the effect of varying $C_0$ and $C_1$, thus modeling scenarios of different overall dust attenuation and extent to which bright galaxies are more dust-obscured. Following \citet{Munoz26}, we use broad priors that encompass the range of reported measurements; $C_0 = [2.5-4.5]$ and $C_1 = [1.1-2.1]$.

\subsection{Modeling scatter}

Stochasticity ($\sig$) describes the variability in UV magnitude at fixed halo mass due to processes such as bursty star formation. Evolving stochasticity with redshift or halo mass has been invoked to explain the abundance of bright galaxies observed at $z\gtrsim10$ \citep{Munoz23, Shen23, Gelli24}. In Sections \ref{sec: mass dependence} and \ref{sec: redshift dependence}, we will discuss physical reasons to expect non-constant variability and describe how we parameterize the dependence of $\sig$ on halo mass and redshift.

\subsubsection{Halo mass dependence} \label{sec: mass dependence}
The shallow potential wells of low-mass halos lose a higher fraction of their gas due to feedback, suppressing star formation \citep{Muratov15, SD15}. The large role of feedback in these halos may cause larger temporal variation in star formation, leading to enhanced stochasticity. \citet{Sun23} and \citet{Gelli24} find evidence in the FIRE simulations for a mass-dependent $\sig$ that increases variability in smaller halos. \cite{Munoz26} also find this trend when jointly fitting to UVLF, galaxy clustering, and H$\alpha$/UV data at $z\sim 6$. We explore the mass dependence of stochasticity by including a linear variation of $\sig$ with $\lt(\Mh/\Msun)$.

\subsubsection{Redshift dependence} \label{sec: redshift dependence}
Another possible explanation for the UVLF is redshift-dependent stochasticity. Density-sensitive timescales such as the dynamical time get shorter towards high redshift, which may cause efficient bursts of star formation before the onset of supernova feedback \citep{FM22,Dekel23}. Various works have found that $\sig$ that changes at higher redshift can explain the $z\gtrsim10$ UVLF \citep{Munoz23, Shen23}. We model redshift evolution of stochasticity linearly with the parameter $d\sig/dz$.

\subsubsection{Jointly modeling halo mass and redshift dependence} \label{sec:evolving sigma}
Combining the mass and redshift dependencies yields:
\be
\label{eq: sigmaUV}
\begin{aligned}
\sig(\Mh, z) &= \sigma_{\UV,0} \\
& + d\sig/dz \times(z-8) \\
& + d\sig/d\lt\Mh\times(\lt(\Mh/\Msun)-11),
\end{aligned}
\ee 

\begin{figure*}
    \centering
    \includegraphics[width=\linewidth]{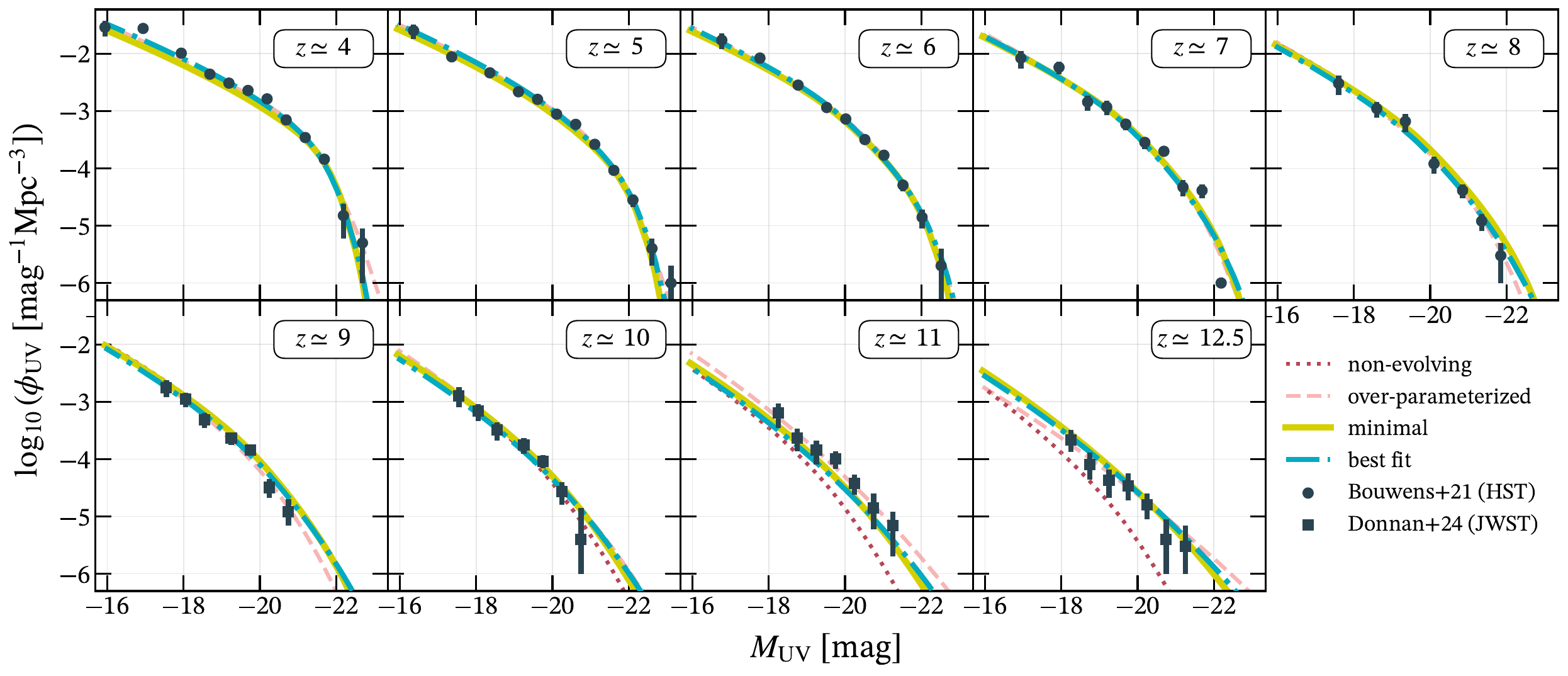}
    \caption{We show UVLF predictions from our four models against HST \citep[$z\simeq4-8$,][]{Bouwens21} and JWST \citep[$z\simeq9-12.5$,][]{Donnan24} measurements, using the best fit values for each parameter. Each redshift bin spans the central value $\pm 0.5$ (save for the highest redshift bin which spans $z=12.5\pm1$). From $z\simeq4-10$, all four models are roughly equivalent in their ability to fit the data. At $z\gtrsim10$, the non-evolving model is unable to reproduce the bright end of the UVLF while both the minimal and best fit models can explain these data. The over-parameterized model is the best fit to the data, with a higher overall amplitude at $z\simeq11$ and a higher bright end at $z\simeq12.5$.}
    \label{fig: UVLF}
\end{figure*}

When considering a non-constant $\sig$, we must impose a physical floor and ceiling for the amount of stochasticity possible, regardless of how that variability evolves with redshift or mass. In our fiducial model, we define the floor, $\min(\sig) = 0.3$ mag, a modest scatter below that which would be imprinted from variable halo accretion rate \citep{RTM19, Mirocha21}. We further discuss this floor in Section \ref{sec: sigma dependencies}. 

Rather than imposing a maximum value of $\sig$, which would limit how broad the $\PMUV$ distribution can be, we instead impose a maximum $L_{\UV}(\Mh)$. This maximum luminosity is defined by the baryonic content of the halo and a minimum timescale for star formation:
\be
\max(\dot M_{\star}) = f_b \Mh / t_{\rm{min}}, 
\ee
where we conservatively set $t_{\rm{min}} = 5$ Myr. 
If $\sig$ grows large enough that the tail of $\PMUV$ exceeds the maximum brightness, the distribution is truncated and renormalized. 

This criterion is very permissive: dynamical times at the centers of halos at $z\sim10$ are typically double or triple this value and it is highly unlikely that a galaxy would convert all of its baryonic content to stars in such a short period. This is by design; the ceiling constrains scenarios of unphysically high $\sig$ that could otherwise be preferred. The models we will discuss in the following sections are not affected by this maximum cut as they do not feature extreme values of $\sig$.

\subsection{Data and fitting procedure} \label{sec: data and fitting}

We use HST UVLF data compiled by~\citet{Bouwens21} for $4 \lesssim z \lesssim 8$ \citep[see also][]{Finkelstein15, Bagley24} and JWST UVLF data compiled by Donnan et~al.~(\citeyear{Donnan24}; see also \citealt{Whitler25, Mcleod26}) for $9 \lesssim z \lesssim 12.5$. These data are shown in Figure \ref{fig: UVLF}; HST data are indicated with circles and JWST data are indicated with squares. While~\citet{Donnan24} report UVLF measurements at $z\simeq14.5$, we elect not to use these in fitting our model, as they correspond to a detection of $\mathcal O(1)$ galaxies and spectroscopic follow-up is currently limited at such early times. We discuss the UVLF at very high redshift in Section \ref{sec: high z}

Though both datasets cover $9 \lesssim z \lesssim 10$, we find that the HST UVLF is systematically lower than the JWST UVLF in this bin. We hypothesize that this is due to the limited filter coverage of HST at that redshift. For this reason, we elect to use the JWST data where the two datasets overlap. 

We constrain our parameters using an Markov Chain Monte Carlo (MCMC) with a (log) likelihood defined as:
\be
-\log\mathcal L(z) = \sum_{i}  \frac{(\phi_{\UV,i}^{\rm obs}-\phi_{\UV,i}^{\rm bin})^2}{2 (\sigma^{\rm obs}_{i})^2}\ ,
\ee
given model prediction $\phi_{\UV,i}^{\rm bin}$, measurement $\phi_{\UV,i}^{\rm obs}$, and measurement error $\sigma^{\rm obs}_{i}$, for which we assume uncorrelated Gaussian errors, allowing for asymmetrical upper and lower error bars. We impose a minimum error of $20\%$ to account for cosmic variance~\citep{SMB22}. The sum is over $\MUV$ bins. We calculate $\log\mathcal L(z)$ at each redshift bin in the dataset and then sum over them (assuming that different redshifts are uncorrelated).

In all models, we vary the four parameters governing star formation efficiency --- $\alpha, \beta,\lt(M_{c}/\Msun), \lt(\epsUV)$ --- and the baseline $\sigma_{\UV,0}$. In some models, we explore the effects of varying the redshift dependence of star formation efficiency and stochasticity as well as the mass dependence of stochasticity. For all parameters, we use broad priors and choose our initial conditions randomly from within those priors. Our chains are 200,000 steps long with a burn-in of 8,000 steps. The burn-in and convergence of chains has been verified visually and by confirming that each walker has at least 50 independent samples of each parameter using the autocorrelation method of \texttt{emcee} \citep{emcee}. We use double the number of walkers as the number of free parameters in a given model. For all parameter values quoted in the rest of the text, we present the median values and $\pm1\sigma$ confidence intervals, unless otherwise noted.

\section{Results} \label{sec: results}

To determine the changes to pre-JWST models that are necessary to explain $z\gtrsim10$ UVLF, we compare models along a spectrum from ``simple but poor fit'' to ``complex but excellent fit''. By bracketing our analysis in this way, we seek to identify relatively simple models that can approximate the goodness of fit of far more complex models. How many free parameters would such models require? Which parameters must we change compared to pre-JWST models and what can they tell us about galaxy formation during cosmic dawn? 

\subsection{Non-evolving and over-parameterized models}

Our simplest model, the \textbf{non-evolving model}, requires four free parameters describing non-evolving star formation efficiency and one for constant stochasticity; dust parameters are fixed at their default values. We identify the best fit parameter values within the non-evolving framework and show the resulting UVLF as the red dotted line in Figure \ref{fig: UVLF}. The low-redshift UVLF data is most constraining and the model is successful at reproducing the $z\simeq 4-10$ data. At $z\gtrsim10$, the model cannot reproduce the bright end of the UVLF, suggesting that some parameters of the halo-galaxy connection must evolve with time.

In our most complex model,  the \textbf{over-parameterized model}, all parameters are allowed to vary freely. This represents the best fit possible within this framework and we will use it as a goalpost against which to compare simpler models. The over-parameterized model is shown in the pink dashed line in Figure \ref{fig: UVLF}. As expected, it is an excellent fit to the $z\simeq4-12.5$ UVLF measurements. We note that the over-parameterized model is the only model able to reproduce the UVLF at $z\simeq11$, where number densities are unexpectedly high (nearly matching measurements at $z \simeq 10$).

\subsection{Minimal model} \label{sec: minimal}
\begin{figure} 
    \centering
    \includegraphics[width=\linewidth]{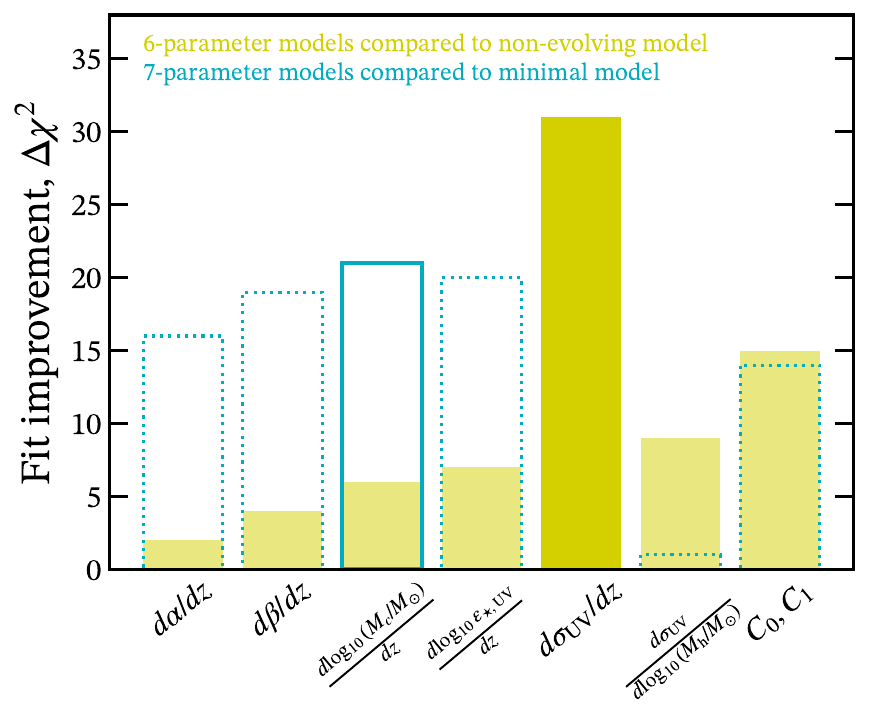}
    \caption{We show the improvement in the goodness of fit when additional free parameters are added or allowed to vary (with dust parameters $C_0$ and $C_1$ varied together). Yellow represents adding additional free parameters to the non-evolving model; varying $d\sig/dz$ produces the most significant improvement in fit and is known as the minimal model (Section \ref{sec: minimal}). Turquoise represents adding additional free parameters to the minimal model, with variation in $d\lt(M_{\rm{c}}/\Msun)/dz$ improving the fit the most. We call this the best fit model (Section \ref{sec: best fit}) to account for the significant improvement in $\chi^2$ as compared to the minimal model. Introducing either $d\lt(\epsUV)/dz$ or $d\beta/dz$ can produce similarly good fits to the best fit model. We will discuss this degeneracy and its implications in Section \ref{sec: sfe evolution}. In both the six- and seven-parameter models, modifying the dust parameters produces the second-largest improvement to the fit, which we discuss in Section \ref{sec: model comparison}.}
    \label{fig: deltachisq}
\end{figure}

We now determine which parameter(s) must evolve to bring our model in line with the data. To do so, we test the impact of adding additional free parameters one at a time to the simple five parameter framework of the non-evolving model. For each free parameter we add to the model, we tune all parameters to their best fit values and measure the improvement in fit via the $\Delta\chi^2$ between the six-parameter model and the best fit non-evolving model, shown in Figure \ref{fig: deltachisq} (yellow bars). 

Allowing stochasticity to evolve with redshift via the parameter $d\sig/dz$ produces the biggest improvement to the non-evolving model, with $\Delta \chi^2\simeq33$. Stochasticity is found to increase toward higher redshift with $d\sig/dz=0.26^{+0.02}_{-0.03}$. We call this model --- a single modification of the non-evolving model --- the \textbf{minimal model}. We discuss the evolution of $\sig$ with redshift in detail in Section \ref{sec: sigma dependencies}.  

We show the UVLF predicted by the best fit values within this framework in turquoise in Figure \ref{fig: UVLF}. Increasing stochasticity with redshift brings the bright end of the UVLF in line with measurements at $z\gtrsim10$, the regime where the non-evolving model falls low relative to observations. This indicates that increasing upscatter in brightness of galaxies in low-mass halos can compensate for the declining abundance of massive halos to produce a significant popuation of UV-bright galaxies that matches observations. 

Nevertheless, the minimal model provides a substantially poorer fit than the over-parameterized model. For reference, we list the $\Delta\chi^2$ between each model and the over-parameterized model in Table \ref{tab:deltachisq}. Motivated by the relatively large $\Delta \chi^2 \simeq 33$ between the minimal and over-parameterized models, we explore the effects of adding additional free parameters.

\begin{table}
    \centering
    \renewcommand{\arraystretch}{1.2}
    \begin{tabular}{|c|c|c|c|c|}
    \hline
         &\textbf{Non-evolving} &  \textbf{Minimal} & \textbf{Best fit} & \textbf{Over-parameterized}\\
         \hline
         $\Delta\chi^2$ & 66 & 33 & 13 & - \\
         \hline
    \end{tabular}
    \caption{Goodness of fit, $\Delta\chi^2$, as compared to the over-parameterized model. The non-evolving model is a significantly worse fit while the minimal and especially best fit models approach the goodness of fit of the over-parameterized model.}
    \label{tab:deltachisq}
\end{table}

\subsection{Best fit model} \label{sec: best fit}
To find a model that balances the parsimony of the minimal model with the excellent fit of the over-parametrized model, we repeat the procedure of adding parameters one at a time while checking the improvement of the fit. This time, however, we add parameters to the minimal model and measure $\Delta\chi^2$ with respect to the minimal model. 

We show the improvement in the fit for each additional parameter in Figure \ref{fig: deltachisq} with the turquoise bars. We find that the biggest change occurs when allowing $d\lt(M_{\rm{c}}/\Msun)$ to vary with redshift, with the data preferring a positive evolution of $d\lt(M_{\rm{c}}/\Msun)/dz = 0.09 \pm 0.02$ and $\Delta\chi^2\simeq 20$ as compared to the minimal model. We discuss the implications of this evolution in Section \ref{sec: sfe evolution}. Similarly to the minimal model, stochasticity increases with redshift in the best fit model, with $d\sig/dz = 0.30\pm0.03$. We will discuss the form of the evolution of $\sig$ with redshift in Section \ref{sec: sigma dependencies}. Compared to the over-parameterized model, $\Delta\chi^2 = 13$, indicating that most of the relevant processes are captured and adding more free parameters will yield diminishing returns. As such, we stop here and dub this the \textbf{best fit model}. We note that varying $d\lt(\epsUV)/dz$ rather than $d\lt(M_{\rm{c}}/\Msun)/dz$ produces a comparable improvement in the model, a point to which we return in Section \ref{sec: sfe evolution}. 

We show the predictions of the best fit model in yellow in Figure \ref{fig: UVLF}. While the minimal and best fit models have similar predictions for most of the redshift range, the best fit model produces a slightly elevated bright end at $z\gtrsim10$.

\subsection{Model comparison} \label{sec: model comparison}

We have compared the minimal and best fit models against the bookends of the simple but inaccurate non-evolving model and the complex but accurate over-parameterized model. Remarkably, we find that just two additional degrees of freedom to the non-evolving model allows our best fit model to fit the data well with 7 fewer free parameters than our most complex model. We present the full parameter constraints from all four models in Appendix \ref{App:Parameters}.

The most important component to add to the non-evolving model is increasing stochasticity with redshift, which is a feature of both the minimal and best fit models. The over-parameterized model, though more complex, also features positive $d\sig/dz$ with a similar value to the minimal and best fit model, $d\sig/dz = 0.35^{+0.09}_{-0.11}$. This indicates that modifying all fourteen parameters in the over-parameterized model allows for refinements on top of the same picture present in the minimal and best fit models rather than significantly changing the physical implications. The specific evolution of $\sig$ is more complex than a simple linear increase; we discuss this evolution in detail in Section \ref{sec: sigma dependencies}. 

The best fit model improves the fit of the minimal model by adding evolution in the critical halo mass where star formation efficiency peaks, $M_{\rm{c}}$. We discuss the implications of this evolution in Section \ref{sec: sfe evolution} and compare the best fit model to a similarly successful model with declining peak star formation efficiency, $\epsUV$. 

Thus far, we have explored possible explanations for the $z\gtrsim10$ UVLF in the form of redshift-dependent stochasticity and modifications to the $f_\star-\Mh$ relation. Another possible explanation for the overabundance of UV-bright galaixes is a lack of dust attenuation, $A_{\UV}$. Our dust prescription (eq. \ref{eq: dust}) depends on the parameters $C_0$ and $C_1$ which govern the net attenuation and its $\MUV$ dependence, respectively. Using the default values of $(C_0, C_1) = (4.43, 1.99)$, there is very little dust attenuation for $\MUV > -21$ at $z\gtrsim8$. Nevertheless, modifications to the dust parameters produce the second largest improvement to the goodness of fit in both the 6-parameter and 7-parameter cases (Figure \ref{fig: deltachisq}). In both instances, the UVLF is better fit with a net decrease in dust attenuation, with the 6- and 7-parameter models preferring very similar $C_0 = 3.04^{+0.29}_{-0.35}$. Both constraints on $C_1$ are broadly consistent with the default value, indicating no modification to the $\MUV-A_{\UV}$ relation. Our $A_{\UV}$ relation featuring decreased $C_0$ aligns with measurements by \cite{Casey14} for nearby galaxies. 

These results indicate that decreased dust attenuation may partially explain the $z\gtrsim 10$ UVLF. Nevertheless, we have demonstrated that modifications to stochasticity and star formation efficiency produce more significant improvements in fit quality within this framework and can explain the data without modifications to dust properties. As such, we devote the remaining discussion to the implications of evolving stochasticity and efficiency.

\section{Discussion} \label{sec: discussion}

\subsection{How does stochasticity depend on redshift and halo mass?} \label{sec: sigma dependencies}
Constraining how stochasticity depends on factors such as redshift and halo mass is crucial for determining its physical origins. As we have demonstrated, allowing for increasing stochasticity with redshift brings our models in line with UVLF data at $z=4-12.5$ (Figure \ref{fig: UVLF}). 

\begin{figure}
    \centering
    \includegraphics[width=\linewidth]{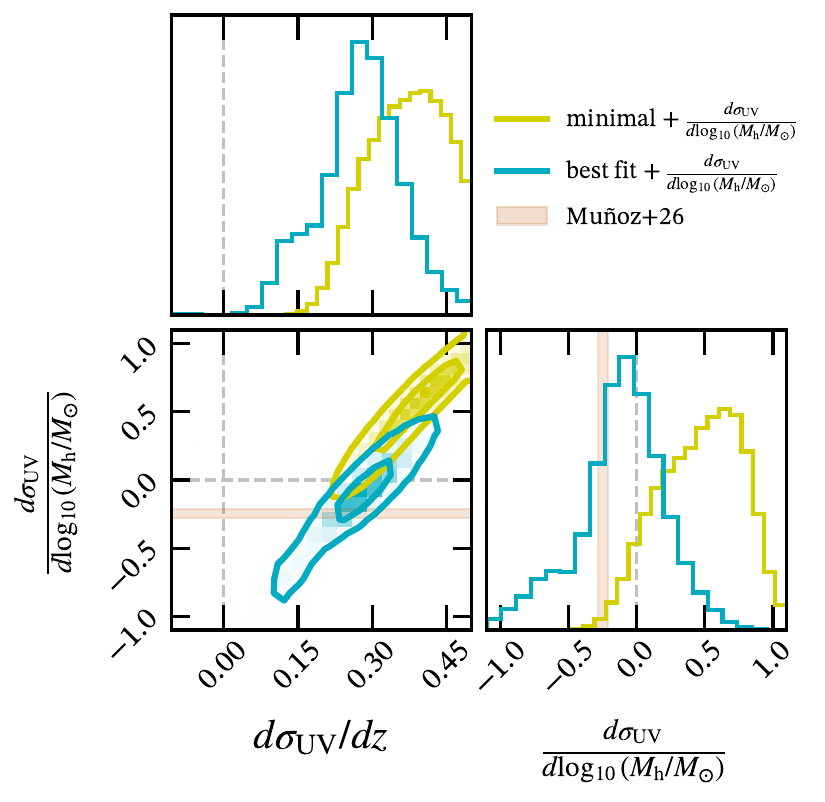}
    \caption{Posterior distribution for the redshift and mass dependencies of stochasticity, $d\sig /dz$ and $d\sig /d\lt (\Mh /\Msun)$, when $d\sig /d\lt(\Mh/\Msun)$ is added to the minimal and best fit models. We find positive redshift evolution of stochasticity, $d\sig/dz > 0$, at high significance. This is true regardless of the choice of model or mass dependence of stochasticity, though we note that more negative $d\sig /d\lt (\Mh / \Msun)$ is correlated with a smaller $d\sig/dz$. Overall, mass dependence is poorly constrained. Both positive and negative values of d$\sig/d\lt (\Mh/\Msun)$ are possible and the choice of model makes a significant difference to its distribution. The constraint on $d\sig /d\lt (\Mh /\Msun)$ from H$\alpha$/UV ratios in \citet{Munoz26} is plotted for comparison and is in good agreement with our best fit model.}
    \label{fig:corner}
\end{figure}

In Figure \ref{fig:corner}, we show the posterior distributions for $d\sig/dz$ and $d\sig/d\lt\Mh$ when $d\sig/d\lt\Mh$ is added to the minimal and best fit models. We choose to highlight these two parameters  and have confirmed that there is no significant degeneracy between $d\sig/dz$ or $d\sig/d\lt(\Mh/\Msun)$ and any other parameter not shown here.

The posterior distribution for the redshift dependence of stochasticity shows a robust preference for $d\sig/dz > 0$ in both models and regardless of the mass dependence of stochasticity. Nevertheless, there is some degeneracy between $d\sig/dz$ and $d\sig /d\lt\Mh$ with lower $d\sig/dz$ implying more negative $d\sig/d\lt\Mh$. This is not surprising: higher $\sig$ in smaller halos naturally implies higher $\sig$ at higher redshift where halos are lower mass on average. Thus, as correlation with redshift decreases, anti-correlation with halo mass increases to compensate. The degeneracy between the redshift and halo mass dependence of stochasticity highlights the importance of joint constraints. If we impose $d\sig/dz=0$, we would measure $d\sig/d\lt(\Mh/\Msun) = -0.93$ in the best fit model, implying significant halo mass dependence that in reality would be better described by redshift evolution. 

We are unable to achieve tight constraints on the mass dependence of stochasticity. In Figure \ref{fig:corner}, the posterior distributions for $d\sig/d\lt\Mh$ shift depending on the model and are broad, encompassing negative and positive values. Our results are consistent with negative $d\sig/d\lt\Mh$ as found by \cite{Munoz26} through fitting to combined UVLF, clustering, and H$\alpha$/UV measurements ($d\sig/d\lt\Mh = -0.25 ^{+0.04}_{-0.03}$, extrapolated from their Figure 9). Adopting this mass dependence barely shifts $d\sig/dz$, resulting in the slightly shallower evolution of $d\sig/dz = 0.26^{+0.02}_{-0.03}$. 

\begin{figure} 
    \centering
    \includegraphics[width=\linewidth]{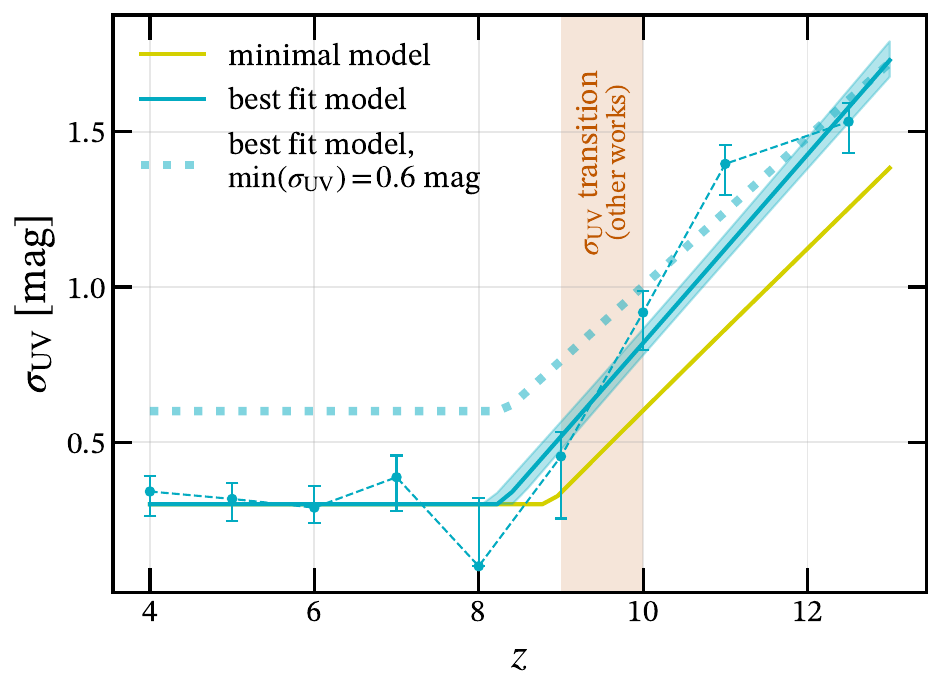}
    \caption{We show the redshift evolution of stochasticity, $\sig$. The median and $1\sigma$ uncertainty region from the best fit model in turquoise is compared to the median from the minimal model in yellow. The points and dashed connecting lines show $\sig$ fit piecewise to each redshift bin with the parameters governing $f_\star$ held fixed at their best fit values. The thick dotted line represents the evolution when the best fit model is modified to have $\min(\sig) = 0.6$ mag. Both the best fit and minimal models feature low stochasticity at low redshift, consistent with $\min(\sig)=0.3$ mag. Stochasticity then rises, beginning at $z\simeq8$ in the best fit model and $z\simeq 9$ in the minimal model. Their slopes are similar with the best fit model showing slightly faster evolution to reach $\sig \simeq 1.6$ mag at $z\simeq 12.5$ while the minimal model reaches $\sig \simeq 1.4$ mag. The behavior of the smoothly evolving best fit model is more or less consistent with piecewise measurements, indicating that our framework is representative of the redshift evolution of stochasticity. The modification with a higher floor exhibits a redshift transition around $z\simeq8$ and reaches a similar magnitude of scatter at $z>11$, indicating that the shape of $\sig(z)$ is independent of the imposed floor. The orange shaded region indicates the redshift range where $\sig$ is found to increase in other models \citep[$z\simeq9-10$;][]{Munoz23, Shen23, KB24}, roughly consistent with our findings.}
    \label{fig: sigz}
\end{figure}

Figure \ref{fig: sigz} demonstrates how stochasticity evolves with redshift in both the minimal and best fit models. Both models show a growth in $\sig$ from a low (minimum) value to reach much larger stochasticity. The models differ only in a few aspects: the redshift where this growth becomes apparent ($z \simeq 9$ in the minimal model and $z\simeq 8$ in the best fit model), and the rate of growth. The best fit model has larger $d\sig/dz$ and larger values of $\sig$ at high redshift than the minimal model. To confirm the uptick in stochasticity, we fit $\sig$ in a piecewise fashion for each redshift bin while holding the parameters governing star formation efficiency constant at their best fit values. Varying $\sig$ freely at each redshift produces a similar evolution with a very low level of scatter consistent with $\sig = 0.3$ mag at $z\lesssim 8-9$ and a linear increase at high redshift. 

We also show a modification to the best fit model wherein we increase the floor on stochasticity from its default 0.3 mag to 0.6 mag, which roughly follows from variations in halo accretion rate from $N$-body simulations \citep{RTM19, MLL21}. Despite the higher floor, stochasticity begins to increase around the same redshift and reaches similar values by $z\simeq11$ as the best fit model. While an increased floor on stochasticity is a worse fit to the data ($\Delta \chi^2 = 10$), the transition to increasing stochasticity around $z\simeq 8$ is a robust result, regardless of the imposed floor.

The finding of a high stochasticity regime starting somewhere in the range $z\simeq 8-10$ is common to some other models. \cite{Munoz23} calibrate parameters to the UVLF and find a smooth evolution in $\sig$ until $z\simeq10$ at which point variability jumps to $\sig\simeq 2$ mag; \cite{Shen23} find that $\sig$ must begin to increase after $z\simeq9$ and must exceed 2 mag to explain observations at $z\gtrsim12$. \cite{KB24} find that $\sig = 0.75$ mag can explain UVLF observations up to $z= 10$, but $\sig$ must grow to $1-1.3$ mag by $z = 13$. We show the redshift range where these studies predict an increase in $\sig$ as the orange shaded region in Figure \ref{fig: sigz}.

The redshift evolution of stochasticity differs from what occurs in many cosmological simulations. \cite{Feldmann25} derive an $f_\star -\Mh$ relation and $f_\star$ scatter directly from high resolution cosmological simulations using FIRE-2 physics \citep{Hopkins18}. This model, which features non-evolving efficiency and $f_\star$ scatter of 0.3 dex (corresponding to $\sig=0.75$ mag), reproduces the UVLF data up to $z\simeq10$. However, the stochasticity required at $z\simeq12$ implies a higher $f_\star$ scatter of 0.6 dex ($\sig = 1.5$ mag). This amount of stochasticity, while in excess of what is produced by $f_\star$ scatter in the simulation, is in good agreement with what we predict at the highest redshifts. Simulations with FIRE-2 physics feature mass-dependent stochasticity, with larger $\sig$ in low-mass halos \citep{Sun23}. Mass-dependent stochasticity naturally implies increasing $\sig$ at higher redshift where halos are smaller on average. But even accounting for the growth of halos over time, mass-dependent stochasticity does not produce enough scatter at $z\gtrsim10$ to match UVLF predictions \citep{Gelli24, Gelli26}, indicating that there may be new mechanisms causing stochasticity in the early universe.

\subsection{Observational evidence for a transition to increased stochasticity}

This study was motivated in part by a plethora of observational evidence that burstiness plays a significant role in galaxy formation before cosmic noon, in contrast to the dominance of steady star formation at $z<2$. Some observational studies beyond the UVLF also note an uptick in burstiness around $z=8-10$, possibly providing additional support for our finding of a transition to increasing stochasticity around $z\gtrsim8$ (Figure \ref{fig: sigz}).

\cite{Ciesla24} and \cite{Dressler24} use independent SED-fitting routines to reconstruct the SFHs of galaxies observed with the JWST Advanced Deep Extragalactic Survey \citep[JADES,][]{JADES1, JADES2}. Both analyses show a transition to a bursty mode of star formation (wherein the fraction of galaxies forming stars in bursts becomes dominant) at early times. \cite{Ciesla24} construct the star-forming main sequence (SFMS) for >5,000 galaxies spanning $6<z<12$ and quantify burstiness through movement around the SFMS \citep{Ciesla23}. Their results point to bursty star formation dominating over continuous star formation around $z=8$, in good agreement with the transition point for $\sig$ predicted by our best fit model. \cite{Dressler24} classify their derived SFHs into categories that reflect bursty vs. continuous star formation, finding an uptick in the fraction of galaxies forming their stars in a single burst around $z=9$. This matches the transition redshift predicted by our minimal model. 

Additional evidence for a transition to enhanced burstiness comes from the scatter in the line-to-UV continuum ratio and equivalent widths (EWs) of nebular emission lines tracing recent star formation. By comparing these measurements for $3<z<9$ with simulated spectra featuring different SFHs, \cite{Mitsuhashi26} find that the scatter in these lines is consistent with significant burstiness and note an increase in the best fit amplitude of bursts around $z=8$. This enhanced burstiness corresponds to an uptick in the amplitude of UV scatter, with $\sig=1.1-1.3$. \cite{Tang26} find that the fraction of galaxies with large H$\beta$ and C~{\small III}] EWs increases at $z>9$ as compared to $z=6-9$, indicating strong SFR upturns consistent with bursty star formation.

While these results remain limited by uncertainties in reconstructing bursty SFHs from SED fitting and nebular conditions in the early universe and do not converge on a single redshift where an uptick in bursty star formation occurs, they qualitatively support our findings of a transition to high stochasticity at $z\gtrsim8$.

\subsection{Theoretical support for a transition to increased stochasticity}

In this section, we discuss mechanisms by which stochasticity may increase towards high redshift. These include variability from gas cycling traced by decreasing equilibrium timescales, decreasing freefall timescales enabling star formation before supernova feedback can regulate it, feedback failure in the dense centers of massive halos, and stochasticity driven by small numbers of discrete star-forming regions.

The equilibrium timescale is a key part of the ``regulator model” of galaxy formation that describes how quickly a galaxy can reach an equilibrium between gas inflow, consumption of gas in star formation, and gas outflows \citep{PM14}. \cite{TFC20} find that the equilibrium timescale decreases with increasing redshift. If the equilibrium timescale becomes shorter than the timescale for gas accretion variability, the SFR can trace fluctuations that are suppressed at lower redshift. While \cite{TFC20} place the transition to high-redshift burstiness somewhere in the $2<z<6$ range, the qualitative prediction that the coincidence between two timescales could cause a rapid transition to burstiness is an intriguing connection to our results. 

Shortening freefall timescales with increasing redshift in disks \citep{FG18, FM22} and dense star-forming clouds \citep{Dekel23} mean that more stars can be produced efficiently before supernova feedback kicks in to regulate star formation. Bursts of efficient star formation produce intense feedback that might completely evacuate the gas from a galaxy. Hence, burstiness may occur in halos that are unable to retain their gas in the face of such feedback, producing a mass and redshift-dependent threshold \citep{FM22} that places more systems in the bursty regime as redshift increases. While \cite{FM22} predict rapid transitions from bursty to steady star formation for halos of a given size, it is difficult to know whether the mass and redshift-dependent threshold and evolving HMF conspire to cause a sharp transition to high stochasticity at a certain redshift as we find here.

High accelerations at the center of large, dense halos can also drive efficient bursts when stellar feedback is insufficient to overcome collapse \citep{Boylan-Kolchin25}. In this case, burstiness is driven by gas consumption, as the central region of a halo must replenish its gas supply before star formation can resume (Straight et~al., in preparation). Star formation with ineffective feedback would occur preferentially at high redshift where halo densities are higher as well as in more massive halos.

Another source of variability is shot noise from the uncorrelated formation and destruction of small numbers of gravitationally bound clusters \citep{FG18}. The number of clusters are expected to decrease when gas fraction increases at high redshift \citep[e.g.][]{Hopkins09}. Additionally, clusters may get larger at early times due to hot, low-metallicity gas that must accumulate to larger masses before collapse is possible \citep{Sugimura24}. These effects may be at play in the CampFIRE-800 simulations \citep{Samuel26} with FIRE-3 physics \citep{Hopkins23} where massive cluster formation is enhanced at $z>9$, with a high percentage of the global star formation rate density occurring in these clumps (Painter et~al., in preparation). On the observational side, very massive clusters with surface densities much higher than typical in the local universe have been identified, with some star-forming clumps dominating the stellar mass of their host galaxies \citep{Vanzella23, Adamo24, Mowla24, Bradac25, Nakane26, Abdurrouf26}. Taken together, these results indicate that star formation may be highly clumpy at early times with the global variability in SFR and UV luminosity enhanced by the short-timescale formation and destruction of small numbers of massive clusters. Nevertheless, \cite{FG18} predict that the effect of decreasing numbers of clusters will be gradual rather than marking a specific threshold for burstiness, in contrast with our findings of a transition.

Each of these processes – gas cycling variability revealed by decreasing equilibrium timescales \citep[see also][where shortening timescales accompany more intense bursts in cosmological simulations]{CKG18}, intense star formation before supernova feedback begins, high acceleration from dense dark matter, and decreasing numbers of bound clusters– could be responsible for the redshift-dependent stochasticity at $z\gtrsim 8$ that we report here. While these physical mechanisms provide support for increasing variability, the corresponding models lack predictions for $\sig(z)$ that can be directly compared to our findings. Nevertheless, future work may be able to distinguish their effects by the timescales on which they act \citep[e.g.][]{Munoz26} with gas accretion expected to produce variations on the longest timescales \citep[100-350 Myr,][]{AA17}, supernova feedback delay on intermediate timescales \citep[$\sim 20$ Myr,][]{FG18}, and the formation and destruction of star-forming clouds on the shortest timescales \citep[5-7 Myr,][]{Benincasa20}. Better constraints on the halo mass dependence of stochasticity will also help distinguish between mechanisms as burstiness driven by dark matter acceleration should occur in the most massive halos while star formation variability caused by supernova feedback delay preferentially affects low-mass halos.

\subsection{Stochasticity at $z \gtrsim14$} \label{sec: high z}

\begin{figure} 
    \centering
    \includegraphics[width=\linewidth]{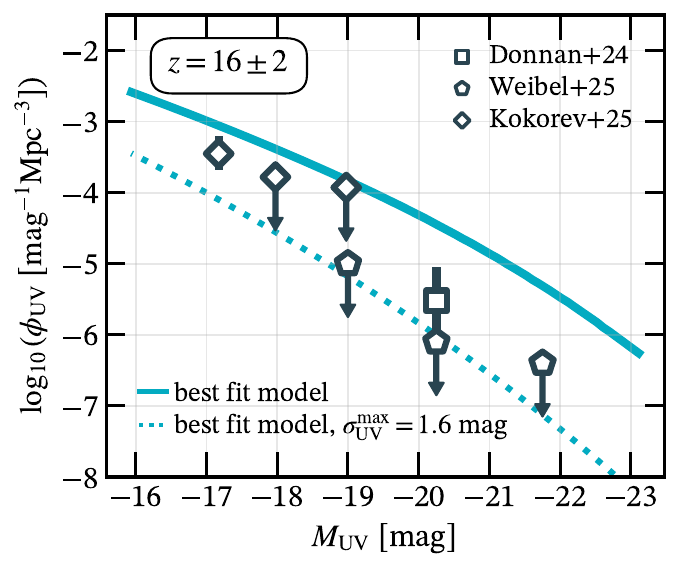}
   \caption{We show predictions for the $z\simeq14-18$ UVLF compared to measurements based on photometric candidates \citep{Kokorev25, Donnan24} and non-detection upper limits \citep{Kokorev25, Weibel25}. None of these data were included in the likelihood when fitting our models. When stochasticity continues to grow linearly, it reaches $\sig=2.0$ mag by $z=14$ and the predicted UVLF exceeds measurements across $\MUV$. By imposing $\sig \leq 1.6$ mag,  we fit most of the observational constraints, indicating a possible ceiling on variability.}
    \label{fig: high z}
\end{figure}

A key test of any model is whether it can reproduce data it wasn't calibrated to. There are a handful of measurements at very high redshift ($z\gtrsim14$) that can be used to test the predictions of our best fit model, specifically that of linearly increasing stochasticity for $z\gtrsim8$. In Figure \ref{fig: high z}, we show the predicted UVLF for our best fit model at $14 \lesssim z \lesssim 18$. 

With linearly increasing $\sig$, the best fit model overshoots both measurements and non-detection upper limits across all brightnesses. The dotted line represents a modification to the best fit model wherein we impose an upper limit on stochasticity, $\sig ^{\rm{max}} = 1.6$ mag. With this ceiling on UV variability, the model fits most of the constraints at $14 \lesssim z \lesssim 18$, although it predicts a lower abundance of galaxies with $\MUV \simeq -17$ than measured by \cite{Kokorev25}. This upper limit does not affect our predictions for $z\lesssim12.5$, where $\sig\lesssim1.6$ mag in our best fit model.

It is reasonable to expect an upper limit on stochasticity. Regardless of upscatter, a halo of a given mass cannot host an arbitrarily bright galaxy due to factors such as limited gas supply and non-instantaneous conversion of gas to stars. If the maximum scatter does fall around $\sig \simeq 1.6$, we predict that stochasticity grows roughly linearly from $z\simeq 8-12.5$, at which point the ceiling is reached and stochasticity becomes constant.

\subsection{Star formation efficiency} \label{sec: sfe evolution}

It is important to consider star formation efficiency, $f_\star$, alongside stochasticity, $\sig$,  as both are able to boost the bright end of the UVLF through increased median brightness or upscattering the luminosity of galaxies in low-mass halos, respectively. Previous works \cite[e.g.][]{RTM19, Munoz23} have demonstrated the degeneracy between efficiency and stochasticity. In this work, we break this degeneracy with our assumption that parameters evolve linearly with redshift. This differs from the approach used by \cite{Munoz23} in which $\sig$ and peak efficiency, $\epsUV$, are fit independently for each redshift bin. Assuming smooth evolution allows us to leverage the better-constrained $z\simeq4-8$ UVLF measurements to inform inferences at $z\gtrsim9$ and is physically motivated by the continuous redshift evolution of timescales relevant to star formation. Within our framework, the data prefer increasing stochasticity at $z\gtrsim8$ over increasing efficiency. 

\begin{figure} 
    \centering
    \includegraphics[width=\linewidth]{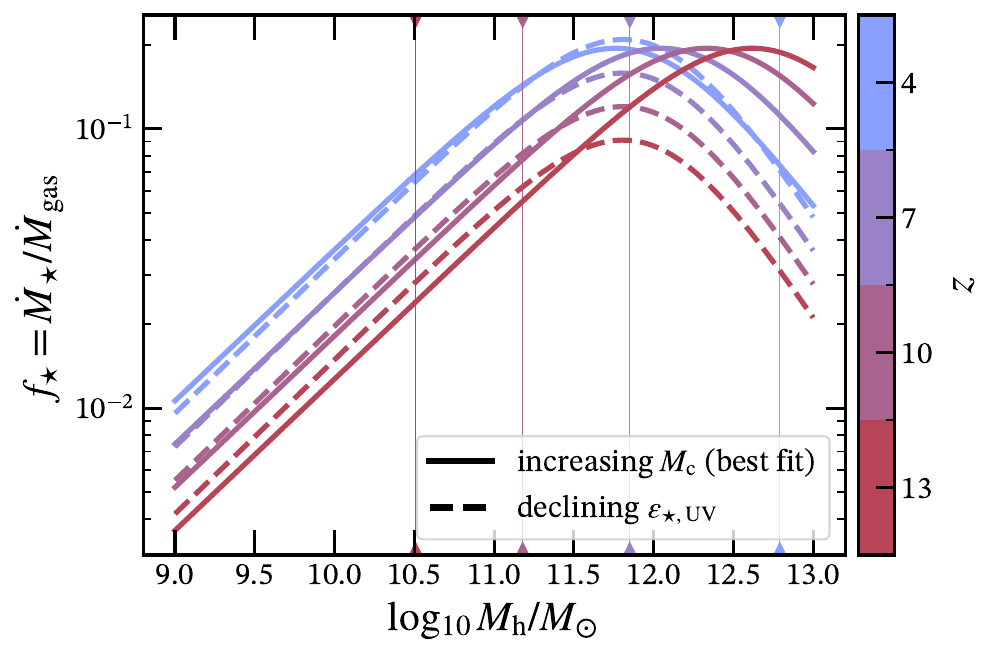}
    \caption{The instantaneous star formation efficiency is shown as a function of halo mass, with redshift evolution indicated by color. The best fit model with increasing critical halo mass, $M_{\rm{c}}$, is compared to a model with declining peak star formation efficiency, $\epsUV$, that provides a similar goodness of fit to the UVLF data. The predicted $f_\star$-$\Mh$ relations match for low-mass halos but diverge for high-mass halos at high redshift, with the best fit model predicting more efficient star formation. The vertical lines represent the halo mass that corresponds to number density $n=10^{-5}\,\rm{Mpc}^{-3}$ at each redshift, approximating the most massive halos that are probed by current surveys. The two models overlap for halos smaller than this cutoff, indicating that available data are unable to distinguish between these scenarios.}
    \label{fig: sfe}
\end{figure}

\begin{figure*} 
    \centering
    \includegraphics[width=\linewidth]{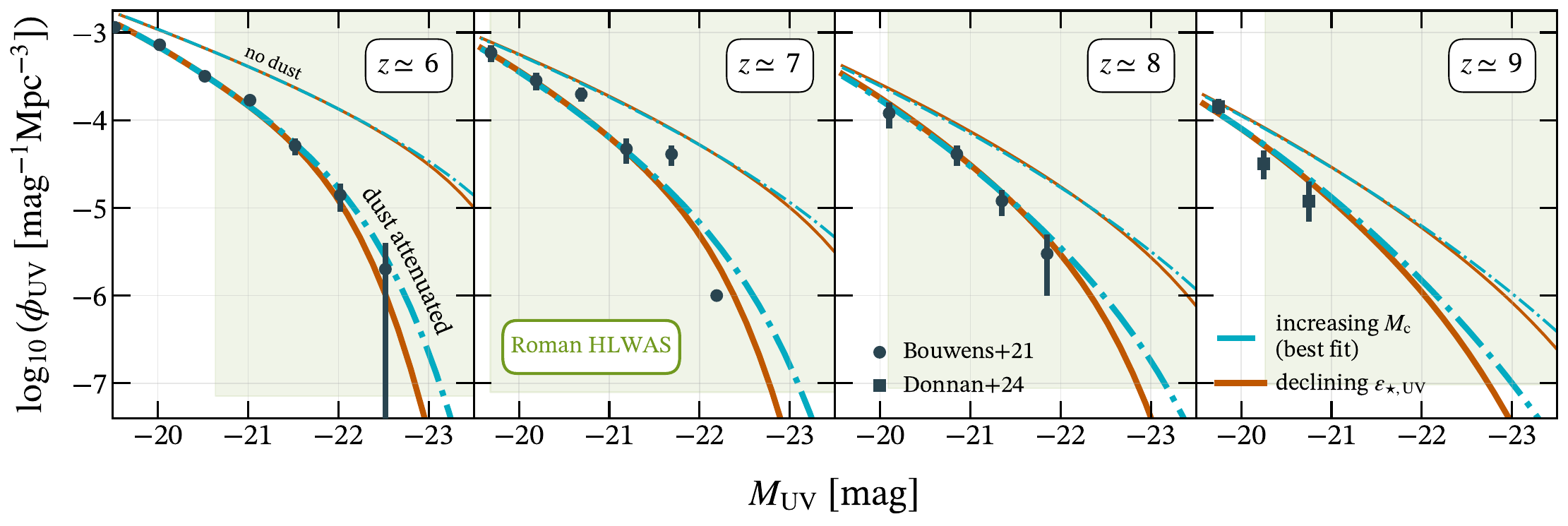}
    \caption{We compare predictions for the bright end of the galaxy UVLF at $z\simeq 6-9$ (with redshift uncertainty $\pm 0.5$ for all bins). The turquoise lines represent the best fit model featuring increasing critical halo mass, $M_{\rm{c}}$, while the orange lines represent the similarly successful model with declining peak star formation efficiency, $\epsUV$. Because dust evolution plays a significant role in shaping the bright end of the UVLF at these redshifts, we also show the dust-free UVLF for comparison. The two possibilities for the evolution of the $f_\star$ - $\Mh$ relation diverge at the very bright end ($\MUV < -21$), where observations with JWST are scarce due to limited survey area. The green shaded region represents where \textit{Roman} will provide UVLF measurements, based on the area and depth of the deep mode of the HLWAS survey. Predicted \textit{Roman} HLWAS data will overlap with the region where the increasing $M_{\rm{c}}$ and declining $\epsUV$ models diverge, allowing us to differentiate between these possibilities and probe star formation in early massive halos.}
    \label{fig: differentiating}
\end{figure*}

In Figure \ref{fig: sfe}, we show $f_\star(\Mh)$ with the best fit model represented by solid lines. The peak star formation efficiency at $\Mh=M_{\rm{c}}$ is defined by $\epsUV$, which also includes possible changes to the stellar mass-to-light ratio due to e.g. a top-heavy IMF (Section \ref{sec: SFR to UV}). In our model, $\epsUV \simeq20\%$ in line with pre-JWST findings \citep[e.g.][]{Tacchella18} and in contrast to models that suggest that $f_{\star} > 50 \%$ explains the $z\gtrsim 10$ UVLF \citep[e.g.][]{Yung25, Mauerhofer25}. We do not specifically test models that predict higher efficiency or a changing IMF in the unique conditions of the early universe (which often feature non-linear evolution with redshift). However, we show that it is possible to explain the $z\gtrsim10$ UVLF with a non-evolving efficiency and IMF.

We note that our framework tracks the evolution of the median $f_\star$ as a function of halo mass. As we assume a normal distribution of $\MUV$ with halo mass (eq. \ref{eq: PMUV}), $f_\star(\Mh)$ is lognormally distributed. This distribution features a longer tail of high $f_\star$ that boosts the \textit{mean} efficiency with respect to the \textit{median} efficiency (with larger UV scatter producing a larger discrepancy). Thus, the redshift evolution of the \textit{median} $f_\star$ and $\sig$ together set the evolution of \textit{mean} $f_\star$.

\subsubsection{Redshift evolution of star formation efficiency}

The key improvement of the best fit model over the minimal model is in the form of positive $d\lt(M_{\rm{c}}/\Msun)/z$, corresponding to a shift in the critical halo mass where star formation efficiency, $f_\star$, peaks. This critical mass, $M_{\rm{c}}$, is thought to be set by a balance of stellar feedback (whose impact decreases with increasing halo mass) and AGN feedback (whose impact decreases with decreasing halo mass). As such, a shifting $M_{\rm{c}}$ could be interpreted as increased star formation suppression by AGN feedback at low redshift \citep{Silk24, Bieri16}.

The effect of increasing $M_{\rm{c}}$ is to decrease star formation efficiency at early times in intermediate and low-mass halos. This is because the shifting peak places the highest efficiencies in massive halos which are very rare at early times and which we are unlikely to observe with current surveys. We represent the redshift evolution of $f_\star$ with the color gradient in Figure \ref{fig: sfe}. We also mark the mass of halos with $n=10^{-5}\,\rm{Mpc}^{-3}$ at each redshift as a rough estimate of the rarest objects probed with typical JWST surveys at $z\gtrsim10$. For halos at those masses and smaller, efficiency uniformly decreases with increasing redshift.

As we have discussed, the normal distribution of $\PMUV$ (eq. \ref{eq: PMUV}) leads to lognormally distributed $f_\star(\Mh)$, with the mean efficiency exceeding the median efficiency. As $\sig$ grows towards higher redshift, the boost to the mean efficiency over the median increases. When we interpret all UV scatter as originating in star formation variability, we find that the mean efficiency at $\Mh = 10^{12} \Msun$ climbs from $f_\star\simeq 20\%$ at $z\simeq8$ to $f_\star\simeq40\%$ at $z\simeq12.5$ in our best fit model as the increase in stochasticity outpaces the decrease in median efficiency. This indicates that the decreasing $f_\star$ in low-mass halos reported here arises to accommodate the increased stochasticity \citep[see also][]{RTM19}. Without this decline, $\sig$ increases less with redshift so as to not overpredict the abundance of bright galaxies (see the shallower evolution of $\sig$ in the minimal model featuring constant $f_\star$ as compared to the best fit model including declining $f_\star$ in low-mass halos, Figure \ref{fig: sigz}).

Because shifting $M_{\rm{c}}$ functions to decrease star formation efficiency in lower-mass halos, the model wherein $\epsUV$ decreases with increasing redshift is nearly completely degenerate with the best fit model, with $\Delta \chi^2 \simeq 0$ (Figure \ref{fig: deltachisq}). The dashed lines in Figure \ref{fig: sfe} represent the alternative $f_\star(\Mh)$ relationship with $d\lt(\epsUV)/dz < 0$. The models are very similar for all but the rarest and most massive halos. We note, in passing, that varying $d\beta/dz$ also has a similar goodness of fit and produces a nearly identical $f_\star(\Mh)$ for halos with $n\geq10^{-5}\,\rm{Mpc}^{-3}$, diverging only at the high mass end.

Differentiating between an \textit{increase} in the critical halo mass due to, e.g., changes in AGN feedback and a \textit{decrease} in median star formation efficiency to balance increasing stochasticity requires observations of massive halos at high redshift. As we show in Figure \ref{fig: differentiating}, there exists an ideal redshift range for these observations where the $f_\star(\Mh)$ relations diverge from one another but the massive halos are not so rare as to make observing their galaxies intractable. Alongside the galaxy UVLF for the two models, we show predictions for the volume and depth probed by the deep tier of the \textit{Roman Space Telescope} High Latitude Wide-Area Survey (HLWAS) deep tier. The volume is calculated for each redshift bin based on the survey footprint; the depth is based on forward models of galaxy photometry and redshift classification \citep[S.Finklestein, private communication, see also][]{FB22, Whitler25}, requiring the survey to be $\gtrsim 50\%$ complete at the limiting magnitude shown. These forecasts indicate that the deep tier of the HLWAS will probe a sufficient volume at $z\simeq6-9$ to understand star formation in large halos where it is currently uncertain. These observations will provide insight into AGN feedback at early times as well as more data with which to constrain the possible mass dependence of stochasticity.

\vspace{8pt}

\section{Conclusions} \label{sec: conclusions}

In this work, we have introduced a model to jointly constrain the redshift and mass dependence of stochasticity needed to explain the surprising abundance of bright galaxies at $z\gtrsim10$. Following previous works, we parameterize stochasticity as scatter in UV magnitude, $\sig$, and describe its dependencies as $d\sig/dz$ and $d\sig/d\lt(\Mh/
\Msun)$. 

We sought to identify the simplest model that can explain observations. To do so, we compared four models with varying complexity, in all cases fitting our free parameters to the $z=4-12.5$ UVLF data. Our findings are as follows:

\begin{enumerate}
    \item While a non-evolving model (i.e., both star formation efficiency and stochasticity constant with redshift) is consistent with observations at $z<10$, it fails to reproduce the UVLF at $z\gtrsim10$ (non-evolving model, Figure \ref{fig: UVLF}). 
    \item Allowing stochasticity to evolve with redshift brings the predictions in line with the data for $z=4-12.5$ (minimal model, Figure \ref{fig: UVLF}), without changes to star formation efficiency or dust properties. Compared to other modifications to the non-evolving model, adding $d\sig/dz$ produces the biggest improvement to the fit, measured as $\Delta\chi^2$ (Figure \ref{fig: deltachisq}). The data show a strong preference for $d\sig/dz > 0$ while the constraints on mass dependence are broader and centered on zero (Figure \ref{fig:corner}). Together, these results indicate that, within our framework, redshift dependent stochasticity is the most likely driver of the $z\gtrsim10$ UVLF while mass dependence is not required to explain observations. 
    \item The evolution of stochasticity with redshift is characterized by a transition to increasing $\sig$ around $z > 8$ (Figure \ref{fig: sigz}). At $z\lesssim8$, $\sig$ is constant and low, though our results are not sensitive to the exact floor on stochasticity. At $z>8$ stochasticity grows at a rate $d\sig/dz = 0.3 \pm 0.03$ mag within our best fit model, reaching $\sig \simeq 1.6$ mag at $z\simeq 12.5$. The finding of a stochasticity transition at high redshift is broadly consistent with the results of other models \citep{Munoz23, Shen23, KB24} and observational indications of a transition to burstier star formation \citep{Ciesla24, Dressler24, Mitsuhashi26, Tang26}. We interpret the redshift transition of stochasticity to be indicative of bursty star formation, with possible connections to shortening star formation timescales, increasing dark matter density, or star formation occurring in fewer massive clusters towards higher redshift. 
    \item When stochasticity continues to grow linearly with redshift, $\sig=2.0$ mag at $z=14$ and the predicted UVLF overshoots measurements at $14 \lesssim z \lesssim 18$, where our model was not calibrated. Predictions are brought in line with  observational constraints when we impose $\sig \leq 1.6$ mag, indicating a potential ceiling on variability.
    \item Beyond increasing stochasticity at $z\gtrsim8$, we find that our model can be improved by allowing for evolution in the relationship between star formation efficiency, $f_\star$, and halo mass. The $f_\star$-$\Mh$ relationship evolves via either a shifting critical halo mass for peak $f_\star$, possibly indicative of decreasing AGN feedback at high redshift, or an overall decrease in median efficiency to compensate for increasing stochasticity (Figure \ref{fig: sfe}). The area and depth of the \textit{Roman} HLWAS will be ideally suited to differentiate between these possibilities (Figure \ref{fig: differentiating}) and probe star formation in the most massive halos at early times.
\end{enumerate}

Our key finding is that allowing stochasticity to increase at $z\gtrsim8$ can explain the UVLF without modification to star formation efficiency or dust properties. This enhanced stochasticity is likely related to increasingly bursty star formation at early times. Future work using tracers beyond the UVLF to constrain the mass dependence and timescales of burstiness will help match this finding to inferences about feedback and the drivers of variability at cosmic dawn.

\FloatBarrier

\section*{Acknowledgements}
The authors thank Steve Finkelstein for sharing \textit{Roman} completeness forecasts. We thank Jason Sun, Volker Bromm, and Sarah Libanore for useful discussions which improved the quality of this work. MBK acknowledges support from NSF grant AST-2408247; HST-GO-16686, HST-AR-17028, JWST-GO-03788, and JWST-AR-06278 from the Space Telescope Science Institute, which is operated by AURA, Inc., under NASA contract NAS5-26555; and from the Samuel T. and Fern Yanagisawa Regents Professorship in Astronomy at UT Austin. 
JBM was supported by the National Science Foundation under Grants AST-2307354 and AST-2408637, and NASA through grant JWST-GO-03224. 
This work was supported by the National Science Foundation under Cooperative Agreement 2421782 and the Simons Foundation award MPS-AI-00010515.

\section*{Data Availability}

The code used to initiate MCMC runs and compute the UVLF given a set of parameters is publicly available at \url{https://github.com/ebregou/modeling_stochasticity}. All data will be shared upon reasonable request. The observational data used in this work are publicly available from the referenced publications. 

\textit{Software:} Our UVLF model makes use of \textsc{Zeus21}\footnote{\url{https://github.com/ZeusCosmo/Zeus21}}\citep{Zeus21} with MCMC chains run using \textsc{emcee} \citep{emcee}. The packages \textsc{numpy} \citep{numpy}, \textsc{astropy} \citep{astropy}, and \textsc{scipy} \citep{scipy} were used for analysis. For data storage, we used \textsc{pandas} \citep{pandas, pandas_software} and \textsc{h5py}\footnote{\url{https://docs.h5py.org/en/stable/index.html}}\citep{hdf5}. Plots were made with \textsc{matplotlib} \citep{matplotlib} and \textsc{corner} \citep{corner}, with \textsc{curved-text} \citep{curved-text} and color palettes generated with the help of \textsc{glasbey}\footnote{\url{https://github.com/lmcinnes/glasbey}} \citep{Glasbey07}.

\textit{AI use:} We used Claude Sonnet 5.5 \citep{Anthropic26}, a large language model, for basic code debugging and to point out areas of the text that could be improved for clarity. Code suggestions were verified by the authors before being incorporated. All text in this manuscript was written by the authors.

\bibliographystyle{mnras}
\bibliography{bibliography}

\appendix

\section{Effect of halo accretion on star formation efficiency and stochasticity} \label{sec: effect of Mhdot} 

Halo accretion rate and star formation efficiency are inversely proportional and degenerate. If a halo accretes more gas, $f_\star$ can be lower to produce the same star formation rate and thus the same brightness.

Different halo accretion models differ significantly in the relationship between accretion rate and halo mass as well as the redshift evolution of accretion rate. Thus, it is important to ensure that our results are robust to choice of halo accretion rate.

By default, we use the \cite{RP16} halo accretion which is a fitting function calibrated to N-body simulations for $z=0-8$. We have run our MCMC chains with two other halo accretion models \citep[see also][]{BD26}: a fitting function calibrated to $z=6-20$ N-body simulations \cite{Yung24} and a simple exponential accretion rate, $\Mh(z)=M_{\rm{h},0}e^{\alpha(z-z_0)}$ \citep{Wechsler02} with $\alpha = 0.79$ as in \cite{Dekel13}. We also analyzed our results when using the \cite{RP16} accretion model for $z=4-8$ and then switching to the \cite{Yung24} accretion model for $z>8$ to match the redshift ranges where each were calibrated. In all cases, the choice of model does not significantly affect our results and the reported trends of increasing $\sig$ and decreasing star formation efficiency in small halos towards higher redshift.

\section{Parameter constraints}
\label{App:Parameters}

In Table \ref{tab: constraints}
we show median and $1\sigma$ parameter constraints from all four models for comparison, alongside the reduced $\chi^2$ ($\chi^2$/d.o.f.) for the best fit parameter values, calculated assuming uncorrelated uncertainties on the UVLF datapoints. In many cases, $\min(\sig)$ and the dust parameters, $C_0$ and $C_1$ are held constant at their fiducial values rather than varying as free parameters; when this occurs, it is indicated by the lack of $1\sigma$ uncertainty on those values. When we vary all five parameters in the non-evolving model, the constraints on $\sigma_{\rm{UV}, 0}$ cluster around $\sigma_{\rm{UV}, 0} = \min(\sig)=0.3$ mag. As such, we hold $\sigma_{\rm{UV}, 0}$ constant at 0.3 mag to get better constraints on the remaining four parameters.

In all models with variable stochasticity (the minimal, best fit, and over-parameterized models), the redshift evolution of $\sig$ is characterized by a constant value of $\sig = \min(\sig)$ at low redshift followed by a linear increase at high redshift. As such, it is possible for $\sigma_{\rm{UV}, 0}$, which represents the value of $\sig$ at $z=8$ (equation \ref{eq: sigmaUV}), to be less than $\min(\sig)$. This indicates that stochasticity has not begun to grow larger than its floor at $z=8$. Using the median values of $\sigma_{\rm{UV}, 0}$, $\min(\sig)$, and $d\sig/dz$, we calculate the redshift when stochasticity begins to grow above its floor to be $z\simeq(8.8, 8.3, 8.9)$ for the minimal, best fit, and over-parameterized models, respectively.

We note that $\chi^2/\rm{d.o.f.}< 1$ for the best fit and over-parameterized models. We expect this to be the case for the over-parameterized model as it includes more free parameters than are necessary to explain the data. In the case of the best fit model, $\chi^2/\rm{d.o.f.}< 1$ may indicate that the error on measurements, for which we imposed a minimum of 20$\%$ to account for cosmic variance (Section \ref{sec: data and fitting}), may be too large.

Overall, comparing parameter values reveals that increasingly complex models generally follow the trends seen in models with fewer free parameters. For example, the minimal, best fit, and over-parameterized models have similar values for $d\sig/dz$. The exception to this trend occurs between the best fit and over-parameterized models with the over-parameterized model preferring $d\lt(M_{\rm{c}}/\Msun)/dz \simeq -0.08$ while the best fit model features $d\lt(M_{\rm{c}}/\Msun)/dz \simeq +0.09$. Nevertheless, the evolution of the $f_\star-\Mh$ relationship may be captured with the negative $d\lt(\epsUV)/dz$ in the over-parameterized model rather than the shifting $M_{\rm{c}}$ of the best fit model (see Section \ref{sec: sfe evolution} for discussion of this degeneracy). The general similarity in key parameters between the models confirms that more complex models offer fine-tuning on top of the key result of increasing stochasticity at $z\gtrsim8$ rather than changing any physical implications.

\begin{table*}
\centering
\label{tab: constraints}
\renewcommand{\arraystretch}{1.6}
\begin{tabular}{>{$}l<{$} d d d d}
\hline
\multicolumn{1}{l}{\textbf{Parameter}} & \multicolumn{1}{c}{\textbf{Non-evolving}} & \multicolumn{1}{c}{\textbf{Minimal}} & \multicolumn{1}{c}{\textbf{Best Fit}} & \multicolumn{1}{c}{\textbf{Over-parameterized}} \\
\hline
\multicolumn{0}{c}{\textbf{Star Formation Efficiency}} \\
\alpha & 0.55^{+0.05}_{-0.04} & 0.58^{+0.05}_{-0.04}& 0.54^{+0.05}_{-0.04} & 0.45^{+0.11}_{-0.09}\\
d\alpha/dz & \multicolumn{1}{c}{-} & \multicolumn{1}{c}{-} & \multicolumn{1}{c}{-} & 0.00^{+0.04}_{-0.03}\\
\beta & 0.94^{+0.29}_{-0.23} & 0.86^{+0.21}_{-0.26}& 0.75^{+0.19}_{-0.16}& 1.09^{+0.50}_{-0.55}\\
d\beta/dz & \multicolumn{1}{c}{-} & \multicolumn{1}{c}{-} & \multicolumn{1}{c}{-} & -0.35^{+0.16}_{-0.10}\\
\lt(M_{\rm{c}}/\Msun) & 12.05^{+0.10}_{-0.12}& 12.00^{+0.10}_{-0.12}& 12.24^{+0.13}_{-0.14}& 11.57^{+0.23}_{-0.24}\\
d\lt(M_{\rm{c}}/\Msun)/dz & \multicolumn{1}{c}{-} & \multicolumn{1}{c}{-} & 0.09^{+0.02}_{-0.02}& -0.08^{+0.03}_{-0.03} \\
\lt(\epsUV) & -0.75^{+0.02}_{-0.02}& -0.74^{+0.02}_{-0.02}& -0.72^{+0.02}_{-0.02} & -1.13^{+0.27}_{-0.25}\\
d\lt(\epsUV)/dz & \multicolumn{1}{c}{-} & \multicolumn{1}{c}{-} & \multicolumn{1}{c}{-} & -0.08^{+0.03}_{-0.03} \\
\hline
\multicolumn{0}{c}{\textbf{Stochasticity}} \\
\sigma_{\UV,0} & 0.3 & 0.08^{+0.08}_{-0.05}& 0.22^{+0.11}_{-0.12}& 0.40^{+0.20}_{-0.21}\\
d\sig/dz & \multicolumn{1}{c}{-} & 0.26^{+0.02}_{-0.03}& 0.30^{+0.03}_{-0.03}& 0.35^{+0.09}_{-0.11}\\
d\sig/d\lt(\Mh/\Msun) & \multicolumn{1}{c}{-} & \multicolumn{1}{c}{-} & \multicolumn{1}{c}{-} & 0.00^{+0.25}_{-0.27} \\
\min(\sig) & \multicolumn{1}{c}{-} & 0.3 & 0.3 & 0.70^{+0.11}_{-0.12}\\
\hline
\multicolumn{0}{c}{\textbf{Dust}} \\
C_0 & 4.43 & 4.43 & 4.43 & 3.80^{+0.50}_{-0.71}\\
C_1 & 1.99 & 1.99 & 1.99 & 1.50^{+0.34}_{-0.27}\\
\hline
\chi^2/\rm{d.o.f.} & 1.39 & 1.07 & 0.77 & 0.64 \\
\hline
\end{tabular}
\caption{For all fourteen parameters, we show the median and $1\sigma$ uncertainty regions for each of the four models, alongside the reduced $\chi^2$ for each model. For $\min(\sig)$, $C_0$, and $C_1$, default values are indicated by the lack of uncertainty. All models with evolving stochasticity show $d\sig/dz > 0$ with high significance, indicating that more complex models follow the general physical intuition that we present here.}
\label{table}
\end{table*}

\bsp	
\label{lastpage}
\end{document}